\documentclass[a4paper,11pt]{article}
\usepackage{pos}
\usepackage{xspace}
\usepackage{cleveref}

\crefname{figure}{Fig.}{Figs.}
\Crefname{figure}{Figure}{Figures}
\crefname{equation}{Eq.}{Eqs.}
\Crefname{equation}{Equation}{Equations}
\crefname{section}{Sec.}{Secs.}
\Crefname{section}{Section}{Sections}

\newcommand{\pp}{\ensuremath{p + p}\xspace}
\newcommand{\pbpb}{\ensuremath{\mathrm{Pb} + \mathrm{Pb}}\xspace}

\newcommand{\oo}{\ensuremath{\mathrm{O} + \mathrm{O}}\xspace}
\newcommand{\nene}{\ensuremath{\mathrm{Ne} + \mathrm{Ne}}\xspace}

\newcommand{\pa}{\ensuremath{p + A}\xspace}
\newcommand{\pdha}{\ensuremath{p / d / {}^3 \mathrm{He} + A}\xspace}
\newcommand{\ppb}{\ensuremath{p + \mathrm{Pb}}\xspace}
\newcommand{\po}{\ensuremath{p + \mathrm{O}}\xspace}

\newcommand{\avg}[1]{\ensuremath{\left\langle #1 \right\rangle}\xspace}
\newcommand{\Ncoll}{\ensuremath{N_{\text{coll}}}\xspace}
\newcommand{\Nch}{\ensuremath{N_{\text{ch}}}\xspace}

\title{First exploration of hard-soft correlations from IP-Glasma}
\ShortTitle{Hard-soft correlations from IP-Glasma}

\author*[a]{Coleridge Faraday}
\author[a,b,c]{W.\ A.\ Horowitz}
\author[d]{Bj\"orn Schenke}

\affiliation[a]{Department of Physics, University of Cape Town,\\
  Private Bag X3, Rondebosch 7701, South Africa}

\affiliation[b]{Department of Physics, New Mexico State University,\\
  Las Cruces, New Mexico 88003, USA}

\affiliation[c]{Theoretical Sciences Visiting Program, Okinawa Institute of Science and Technology Graduate University,\\
  Onna, 904-0495, Japan}

\affiliation[d]{Physics Department, Brookhaven National Laboratory,\\
  Upton, NY 11973, USA}

\emailAdd{frdcol002@myuct.ac.za}
\emailAdd{wa.horowitz@uct.ac.za}
\emailAdd{bschenke@bnl.gov}

\abstract{
  We present the first self-consistent, first-principles, event-by-event framework for high-$p_T$ hadron production that incorporates correlated hard and soft particle production within a single theoretical approach. Using IP-Glasma, the model simultaneously generates the semi-hard (${\sim} 10$ GeV) gluon spectrum and the soft (${\lesssim} 2$ GeV) gluon multiplicity, both subsequently hadronized, enabling a consistent treatment of centrality bias in both large and small systems. With parameters constrained by a previous Bayesian analysis of HERA data, we validate the model against measured multiplicity distributions and present predictions for the minimum-bias and centrality-dependent nuclear modification factors in \pbpb{} and \ppb{} collisions, finding good agreement with the experimental trends from initial-state physics alone. While the resulting centrality-dependent $R_{p\mathrm{Pb}}$ is in good agreement with data, the model overshoots the measurement in the most central collisions, leaving room for final-state energy loss. Finally, we predict a sizable centrality bias in \oo{} collisions.
}

\FullConference{13th International Conference on Hard and Electromagnetic Probes of High-Energy Nuclear Collisions (HardProbes2026)\\
21-26 June 2026\\
Nashville, Tennessee, USA\\}

\begin{document}
\maketitle

\section{Introduction}
\label{sec:intro}

The formation of a quark-gluon plasma (QGP) in heavy-ion collisions is established from a variety of observables~\cite{PHENIX:2004vcz,Busza:2018rrf}, most famously the low-$p_T$ $v_2$, which is nonzero due to elliptic flow as predicted by hydrodynamics~\cite{STAR:2000ekf,ALICE:2010suc}, and the nuclear modification factor
\begin{equation}
  R_{AB}(p_T) \equiv \frac{1}{\avg{\Ncoll}} \frac{d^3 \Nch^{AB} / d^2 p_T\, dy}{d^3 \Nch^{pp} / d^2 p_T\, dy},
  \label{eqn:raa}
\end{equation}
where $\avg{\Ncoll}$ is the mean number of binary nucleon-nucleon collisions, usually computed with a Glauber model.
At high $p_T$, $R_{AA}$ is significantly less than one because of partonic energy loss, or \emph{jet quenching}~\cite{PHENIX:2001hpc,STAR:2003fka,ALICE:2010yje}.
Surprisingly, bulk observables including the low-$p_T$ $v_2$ are also in qualitative agreement with hydrodynamic models in high-multiplicity \pdha{} and \pp{} collisions~\cite{CMS:2012qk,ATLAS:2012cix,PHENIX:2018lia,CMS:2010ifv}.
However, there has been no conclusive measurement of jet quenching in these high-multiplicity small systems: the so-called \emph{small-system energy loss puzzle}~\cite{Grosse-Oetringhaus:2024bwr}.

The 2025 \oo{} and \nene{} runs at the LHC were proposed, in part, to make progress on this puzzle by finding an intermediate system in which both low-$p_T$ $v_2 > 0$ and high-$p_T$ $R_{AA} < 1$ could be observed~\cite{Citron:2018lsq,Huss:2020dwe,Brewer:2021kiv}.
Both were indeed measured~\cite{ALICE:2025luc,ATLAS:2025nnt,CMS:2025bta,ALICE:2026zck}, with the suppression consistent with energy loss predictions~\cite{Faraday:2025pto,Huss:2020dwe,Huss:2020whe,vanderSchee:2025hoe,Pablos:2025cli,Zakharov:2025mbk}.
One route toward smaller QGP droplets is to collide even lighter ions~\cite{Faraday:2025prr}; a complementary route, followed here, is to improve the modeling of \pa{} collisions.

The central difficulty in \pa{} collisions is that QGP signatures appear mostly in high-multiplicity events, where high-$p_T$ yields are sensitive to hard-soft correlations at fixed impact parameter.
These correlations drive the centrality-selected $R_{p\mathrm{Pb}}$ above unity in central and below unity in peripheral collisions~\cite{ALICE:2014xsp}, contrary to the scaling expected from energy loss~\cite{Faraday:2024qtl,Faraday:2025pto,Faraday:2025prr}, and complicate both the measurement and the prediction of jet quenching.
Existing descriptions capture only part of the physics: energy-momentum conservation~\cite{Kordell:2016njg,JETSCAPE:2024dgu} gives a negative correlation, opposite to \ppb{} data; color fluctuations~\cite{Alvioli:2013vk} apply at large Bjorken $x$; and \pp{} event generators combined with a Glauber model~\cite{ALICE:2014xsp,Loizides:2017sqq} give binary scaling of soft production, contrary to data.

We argue that IP-Glasma~\cite{Schenke:2012wb,Schenke:2012hg}, based on the Color Glass Condensate (CGC)~\cite{Gelis:2010nm}, provides a unified framework.
At $5\,\mathrm{GeV} \lesssim p_T \lesssim 20\,\mathrm{GeV}$ the LHC probes $x \sim 10^{-3}$, where the CGC is appropriate and gluons dominate pion production.
We produce \emph{all} particles, soft and semi-hard, from the same event-by-event gluon fields, so hard-soft correlations are generated rather than imposed.
With the fluctuating proton constrained by a Bayesian analysis of HERA data~\cite{Mantysaari:2022ffw}, our predictions require no further tuning beyond an overall normalization.
These proceedings summarize Ref.~\cite{Faraday:2026ztw}, to which we refer the reader for details.

\section{Model}
\label{sec:model}

Color charges are sampled from the IP-Sat dipole model~\cite{Kowalski:2003hm} fit to HERA data. Each nucleon has $N_q = 3$ hotspots with log-normally fluctuating saturation scales; nucleons in O and Pb follow variational Monte Carlo~\cite{Carlson:1997qn} and Woods--Saxon distributions, respectively.
The fields are evolved with the classical Yang--Mills equations on a 2D lattice of spacing $a = 0.015\,\mathrm{fm}$, fine enough for $p_T \lesssim 20\,\mathrm{GeV}$.
The gluon spectrum at $y = 0$, with running coupling at $\tilde{\mu} = p_T/2$~\cite{Schenke:2013dpa}, is hadronized with DSS fragmentation functions~\cite{deFlorian:2007aj}.
The normalization is fixed once, to the ATLAS $5.02\,\mathrm{TeV}$ \pp{} spectrum at $5$--$15\,\mathrm{GeV}$~\cite{ATLAS:2022kqu}, for all systems.
We use 20 parameter sets sampled from the HERA posterior~\cite{Mantysaari:2022ffw}, with $\sim 5000$ events per system; systems entering a ratio observable (such as the $R_{AA}$) share a parameter set, and the $16$th--$84$th percentile range defines the systematic band.
Centrality is defined by percentiles of the midrapidity multiplicity, comparable to the ALICE CL1 estimator ($|\eta| < 1.4$)~\cite{ALICE:2014xsp}.
We use the experimentally reported $\avg{\Ncoll}$ in \cref{eqn:raa} when available.

\section{Results}
\label{sec:results}

\begin{figure}[!t]
  \centering
  \includegraphics[width=0.97\linewidth]{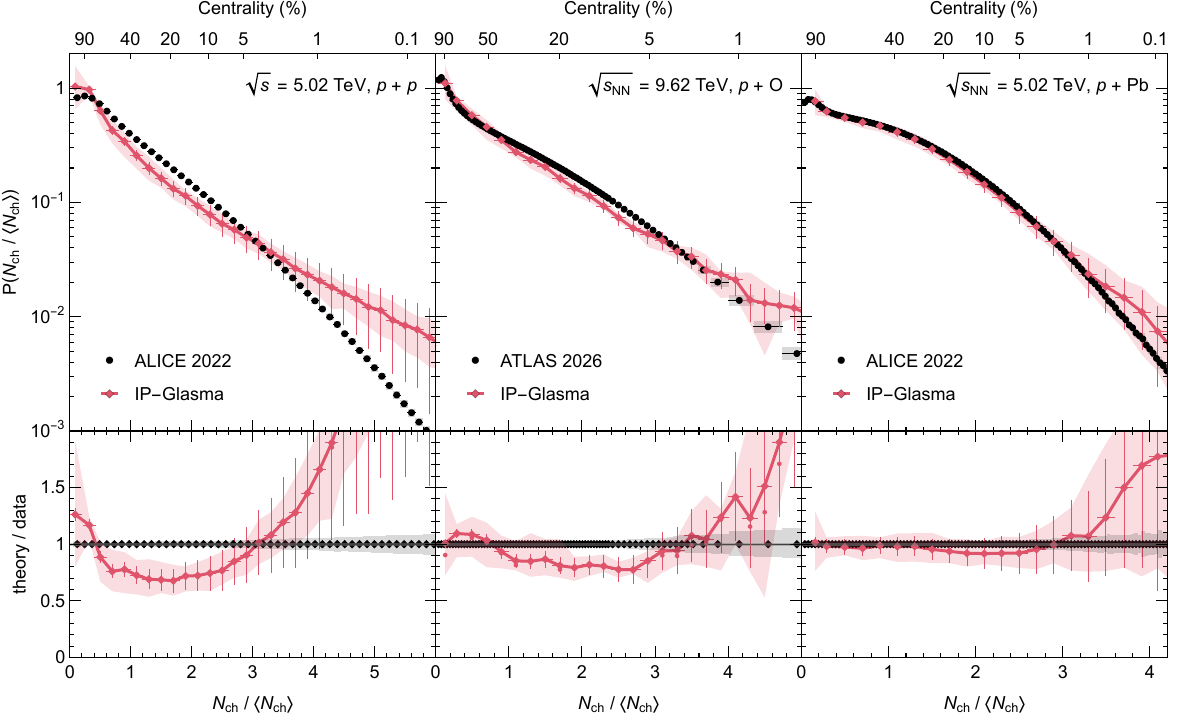}
  \caption{Self-normalized multiplicity distribution $P(\Nch/\avg{\Nch})$ for charged hadrons in \pp{} (left), \po{} (center), and \ppb{} (right) collisions, with centrality on the upper axes; bottom panels show the ratio of IP-Glasma to data. IP-Glasma: red curves with statistical error bars and systematic bands; data~\cite{ALICE:2022xip,ATLAS:2026xcm}: black circles with gray systematic boxes and statistical uncertainty smaller than the marker.}
  \label{fig:pnch}
\end{figure}

Since centrality is defined by the soft multiplicity, we first validate the soft sector: \cref{fig:pnch} shows the self-normalized multiplicity distributions $P(\Nch/\avg{\Nch})$ in \pp{}, \po{}, and \ppb{} collisions.
The data are described to within $20\text{--}30\%$ in all three systems over $1\text{--}100\%$ centrality\footnote{The agreement in \oo{} and \pbpb{} is similar; see Ref.~\cite{Faraday:2026ztw}.}.
Above $\Nch/\avg{\Nch} \sim 4$ (${\lesssim}1\%$ centrality), IP-Glasma overpredicts the data, possibly because the log-normal saturation-scale fluctuations have too heavy a tail; our most central class, $0$--$5\%$, should be largely unaffected.

In minimum-bias \ppb{} collisions we find $R_{p\mathrm{Pb}} \simeq 1.2 \pm 0.3$ for $p_T \gtrsim 5\,\mathrm{GeV}$~\cite{Faraday:2026ztw}, consistent with the measured $\simeq 1.1 \pm 0.1$~\cite{ALICE:2014xsp,ATLAS:2022kqu}.
The large uncertainty reflects the inelastic cross section: $R_{AB} \propto \sigma^{pp}_{\text{inel}}$, which is $74 \pm 25\,\mathrm{mb}$ across the posterior (driven by the hotspot size) versus $70 \pm 5\,\mathrm{mb}$ in the Glauber determination of \Ncoll. Samples reproducing the measured $\sigma_{\text{inel}}$ also reproduce the measured $R_{p\mathrm{Pb}}$.
For centrality-selected results we remove this offset sample by sample, defining the rescaled nuclear modification factor
\begin{equation}
  \tilde{R}_{AB} \equiv R_{AB}\, \sigma_{\text{inel}}^{NN,\,\text{Glauber}} / \sigma_{\text{inel}}^{pp,\,\text{IPG}},
  \label{eqn:rescaled}
\end{equation}
which leaves the central values unchanged and shrinks the band by a factor of ${\sim}4$.
The minimum-bias $R_{p\mathrm{O}} \simeq 1.01$ and $R_{\mathrm{OO}} \simeq 1.05$ (cross-section normalized) show no suppression: the model describes the \po{} data but not the suppression in \oo{}~\cite{ALICE:2026zck}, as expected if \oo{} produces a hot medium in which partons lose energy~\cite{Faraday:2025pto}.

\begin{figure}[!t]
  \centering
  \includegraphics[width=0.46\linewidth]{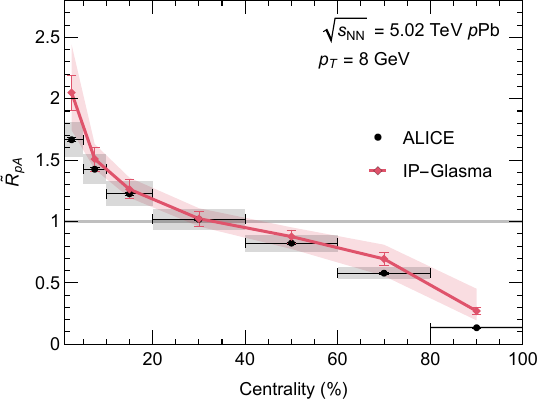}\hfill
  \includegraphics[width=0.46\linewidth]{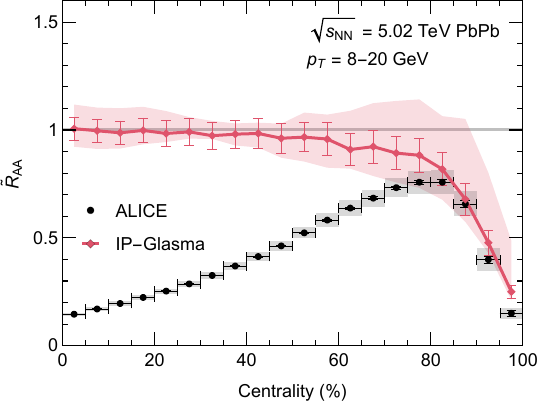}
  \caption{$\tilde{R}_{AB}$ versus centrality for charged hadrons at $5.02\,\mathrm{TeV}$ in \ppb{} (left, $p_T \simeq 8\,\mathrm{GeV}$) and \pbpb{} (right, $ p_T = 8$--$20\,\mathrm{GeV}$). IP-Glasma: red diamonds with statistical error bars and systematic bands; ALICE data~\cite{ALICE:2014xsp,ALICE:2018ekf}: black circles with gray systematic boxes and fences for statistical uncertainty.}
  \label{fig:rab_cent}
\end{figure}

\Cref{fig:rab_cent} (left) shows $\tilde{R}_{p\mathrm{Pb}}$ at $p_T \simeq 8\,\mathrm{GeV}$ as a function of centrality. Constrained only by HERA data, IP-Glasma reproduces the measured enhancement in central and suppression in peripheral collisions~\cite{ALICE:2014xsp} to within ${\lesssim}10\%$ over $5$--$60\%$ centrality.
In $0$--$5\%$ the IP-Glasma result is ${\sim}25\%$ above the data, consistent within uncertainties but leaving room for final-state energy loss~\cite{Faraday:2024qtl,Faraday:2025pto}. In $80$--$100\%$ it is a factor of two above the data, consistent with the missing ``jet-veto bias''~\cite{ALICE:2014xsp}, in which the jet's own multiplicity moves events with a hard scattering to more central classes.
In \pbpb{} (\cref{fig:rab_cent}, right), without energy loss $\tilde{R}_{AA} \simeq 1 \pm 0.1$ for $0$--$60\%$, a factor of ${\sim}7$ above the data in central collisions. Strikingly, the model captures the sharp drop of $R_{AA}$ toward $80$--$100\%$~\cite{ALICE:2018ekf} without final-state effects.

\begin{figure}[!t]
  \centering
  \includegraphics[width=0.46\linewidth]{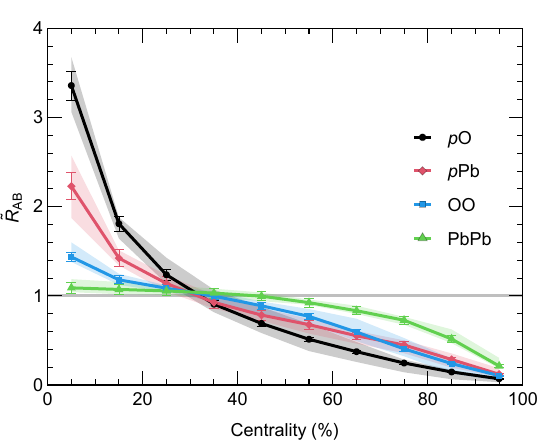}\hfill
  \includegraphics[width=0.40\linewidth]{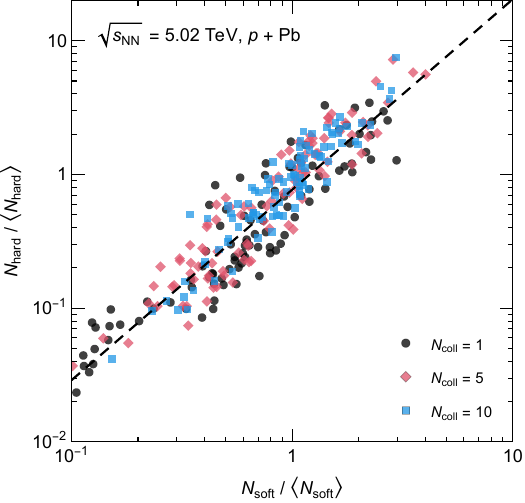}
  \caption{Left: $\tilde{R}_{AB}$ versus centrality for \po{} (black circles), \ppb{} (red diamonds), \oo{} (blue squares), and \pbpb{} (green triangles); bands are systematic uncertainties. Right: hard ($p_T > 4\,\mathrm{GeV}$) versus soft ($p_T < 2\,\mathrm{GeV}$) yield, each normalized to its mean, in \ppb{} at fixed $\Ncoll = 1$ (black circles), $5$ (red diamonds), and $10$ (blue squares); dashed line: power-law fit.}
  \label{fig:system_mech}
\end{figure}

\Cref{fig:system_mech} (left) compares all four systems, using the IP-Glasma \Ncoll{} since no experimental values exist for \po{} and \oo{}. The deviation from binary scaling is ordered by system size: $\tilde{R}_{AB} \sim 1.05$, $1.4$, $2.2$, and $3.4$ in $0$--$5\%$ \pbpb, \oo, \ppb, and \po{}. Therefore, \oo{} carries a sizable centrality bias, which must be accounted for in centrality-selected $R_{\mathrm{OO}}$.

These correlations arise because soft and hard particles are produced by the same color fields: even at fixed $\Ncoll$ and $N_{\text{part}}$, $N_{\text{hard}} \propto N_{\text{soft}}^{1.3}$ with correlation coefficient $r = 0.9$ (\cref{fig:system_mech}, right). An upward soft fluctuation thus moves an event to a more central class while raising its hard yield, giving $R_{AB} > 1$, and vice versa.
With few participating nucleons these color-field fluctuations are large, so the bias persists in every \ppb{} class and in peripheral \pbpb{}; in central \pbpb{} they average out, giving $R_{AA} \approx 1$. See Ref.~\cite{Faraday:2026ztw} for a quantitative analysis.

\section{Conclusions}
\label{sec:conclusions}

By producing soft and semi-hard particles from the same gluon fields, IP-Glasma computes the centrality-dependent $R_{AB}$ for the first time.
Constrained by HERA data and one overall normalization, the model describes multiplicity distributions in all systems, minimum-bias $R_{p\mathrm{Pb}}$ and $R_{p\mathrm{O}}$, the centrality dependence of $R_{p\mathrm{Pb}}$, and the sharp drop of peripheral $R_{AA}$, without final-state effects.

For the small-system energy loss puzzle, initial-state correlations alone overshoot the measured $R_{p\mathrm{Pb}}$ in $0$--$5\%$ by ${\sim}25\%$, leaving room for modest final-state energy loss, while in \oo{} we predict a ${\sim}40\%$ enhancement of the $0$--$5\%$ $R_{\mathrm{OO}}$ from centrality bias alone, which must be accounted for when interpreting future centrality-selected $R_{\mathrm{OO}}$ measurements.
In the future, constraining the proton to the measured $\sigma_{\text{inel}}$ would remove the main uncertainty, a vacuum parton shower would capture the jet-veto bias, and hydrodynamics plus energy loss~\cite{Faraday:2025pto} would unify low- and high-$p_T$ observables.

\acknowledgments
This research was conducted in part by WAH while visiting the Okinawa Institute of Science and Technology (OIST) through the Theoretical Sciences Visiting Program (TSVP). Computations were performed using facilities provided by the University of Cape Town's ICTS High Performance Computing team (\href{http://hpc.uct.ac.za}{hpc.uct.ac.za}) and the Centre for High Performance Computing (CHPC), South Africa. This work was supported in part by the National Research Foundation of South Africa (reference numbers PMDS240606224849 and 65212). CF and WAH thank the National Research Foundation and the SA-CERN collaboration for their generous financial support during the course of this work. CF thanks the National Institute for Theoretical and Computational Sciences (NITheCS) and the University of Cape Town Science Faculty PhD Fellowship for their generous financial support. This work is supported by the U.S.\ Department of Energy, Office of Science, Office of Nuclear Physics, under DOE Contract No.\ DE-SC0012704 and within the framework of the Saturated Glue (SURGE) Topical Theory Collaboration (BPS).

\renewcommand{\bibfont}{\footnotesize}
\setlength{\bibsep}{0pt}
\IfFileExists{JHEP.bst}{\bibliographystyle{JHEP}}{\bibliographystyle{unsrtnat}}%
\bibliography{HardProbes2026}

\end{document}